\documentclass[sigconf,10pt]{acmart}

\usepackage{booktabs}
\usepackage{graphicx}
\usepackage{tikz}

\usetikzlibrary{arrows.meta,positioning}

\begin{document}

\copyrightyear{2026}
\acmYear{2026}
\setcopyright{cc}
\setcctype{by}
\acmConference[HotNets '26]{The 25th ACM Workshop on Hot Topics in Networks}{November 16--17, 2026}{Salt Lake City, UT, USA}
\acmBooktitle{The 25th ACM Workshop on Hot Topics in Networks (HotNets '26), November 16--17, 2026, Salt Lake City, UT, USA}
\acmDOI{10.1145/3847290.3859949}
\acmISBN{979-8-4007-3029-0/2026/11}

\title{Infer, Don't Negotiate:\\Unilateral ML-Based Cipher Selection for DNSSEC}

\author{Stefan Schmid\textsuperscript{$\ast\|$}, Haya Schulmann\textsuperscript{$\dagger\P$},
  Juan Vanerio\textsuperscript{$\ddagger{\ast}{\ast}$}, Michael Waidner\textsuperscript{$\S\P\|$}}
\affiliation{%
  \institution{\small\textsuperscript{$\ast$}TU Berlin, Germany\quad
    \textsuperscript{$\dagger$}Goethe-Universit\"at Frankfurt, Germany\quad
    \textsuperscript{$\ddagger$}University of Vienna, Austria\quad
    \textsuperscript{$\S$}TU Darmstadt, Germany\\
    \textsuperscript{$\P$}ATHENE, Germany\quad
    \textsuperscript{$\|$}Fraunhofer SIT, Germany\quad
    \textsuperscript{${\ast}{\ast}$}Austrian Institute of Technology, Austria}
  \country{}}
\renewcommand{\authors}{Stefan Schmid, Haya Schulmann, Juan Vanerio, and Michael Waidner}
\renewcommand{\shortauthors}{Stefan Schmid, Haya Schulmann, Juan Vanerio, and Michael Waidner}

\begin{abstract}
Cryptographic agility, migrating to stronger algorithms, is a prerequisite for DNSSEC's long-term security, yet it is stuck: almost all signed domains use a single algorithm. Cipher-suite negotiation needs changes at \emph{both} ends and hence has still not been deployed. We reframe the deadlock as \emph{inference} rather than negotiation: the capabilities of a resolver can be inferred from its query. Our key observation is that a nameserver can predict the strongest algorithm the resolver accepts from queries and serve that \emph{unilaterally}, with no resolver-side change. The prediction is performed by a {\em capability oracle}, which can be instantiated with any method that predicts which algorithms a resolver validates, e.g., a learned classifier. We implement the oracle using an off-the-shelf random forest, and show experimentally that it predicts per-algorithm support at Matthews Correlation Coefficient (MCC) $\geq 0.88$. On queries the forest has not previously seen, serving Ed448 fails for 1\% of queries from validating resolvers instead of $54.5\%$ with a naive baseline, i.e., serving Ed448 to every validating resolver, with no oracle.

Inference matches a plain dual-signed zone's availability while shrinking responses and reducing the attack surface and opening a migration path. Our proposal is downgrade-resilient independent of predictor accuracy. The ideas in this research extend to other migrations that lack negotiation.

\end{abstract}

\ccsdesc[500]{Security and privacy~Network security}
\ccsdesc[300]{Networks~Network protocols}
\ccsdesc[300]{Computing methodologies~Machine learning}
\keywords{DNSSEC, cryptographic agility, algorithm negotiation, post-quantum
migration, machine learning}

\maketitle

\section{Introduction}
\label{sec:intro}
DNSSEC secures Domain Name System (DNS) by signing resource records, so resolvers
can verify that answers are authentic~\cite{rfc9364,rfc4035}. Its long-term
security depends on \emph{cryptographic agility}, retiring weak algorithms and
adopting strong ones as cryptanalysis advances and the post-quantum transition
nears~\cite{rfc7696}. DNSSEC was designed to be agile: thirteen signing algorithms
are registered, and a zone owner may sign with any subset of
them~\cite{ianaDnssecAlg,rfc8624}.

{\bf Agility has stalled.} Almost all signed zones pin a single algorithm
(\S\ref{sec:measurement})~\cite{chung2017longitudinal}, because signing with a
stronger algorithm that an old resolver does not recognize can break resolution
or, worse, \emph{downgrade} the zone to unvalidated and reopen it to cache
poisoning~\cite{heftrig2023downgrading,heftrig2023offpath}. The textbook remedy,
cipher-suite negotiation~\cite{herzberg2014less,herzberg2015cipher}, needs new
signaling at \emph{both} ends, and neither proposal was standardized or deployed.
The agility an operator can exercise today is bounded by the weakest resolver it
is unwilling to break.

\textbf{Infer, don't negotiate.}
A resolver already
discloses its capabilities implicitly, in the bits of every query it sends (its
source address and network, its EDNS options and advertised buffer size).
A nameserver need not be \emph{told} which algorithms a resolver supports; it can
\emph{predict} them. Agility, long treated as a coordination problem, becomes a
\emph{server-side inference} problem one party can solve unilaterally.

\textbf{Contributions.} We: (1)~reframe DNSSEC algorithm agility as a unilateral inference problem deployable without requiring changes on the resolvers
(\S\ref{sec:deadlock}-\S\ref{sec:approach});
(2) design our mechanism: dual-signed zones, a stripping middlebox, and a conservative-algorithm floor with a source-authentication gate that make downgrade resilience independent of the \emph{capability oracle} predicting what each resolver
validates (\S\ref{sec:approach}, \S\ref{sec:security}); (3) instantiate the
oracle with off-the-shelf trees and test against behavioral ground truth: it
reproduces direct tests of four public operators, and on client sessions it has
never seen it reduces the failures of serving Ed448 from $54.5\%$ to $1\%$
(\S\ref{sec:groundtruth}); (4) evaluate
on $\sim$10M resolvers showing that \emph{availability parity is the ceiling}, and show what filtering offers below it (smaller responses, a reduced attack
surface, a migration path) (\S\ref{sec:feasibility}); (5) show that our proposal applies beyond DNSSEC, and provide directions for future work (\S\ref{sec:discussion}).

\section{The Agility Deadlock}
\label{sec:deadlock}
DNSSEC has barely exercised its algorithm choice.

\noindent\textbf{Negotiation needs both ends.} DNSSEC, unlike TLS or IPsec, has no
cipher-suite negotiation: the resolver does not announce which algorithms it
validates, and the nameserver cannot ask. Proposals to add it introduce changes on
resolvers \emph{and} nameservers~\cite{herzberg2014less,herzberg2015cipher}.
Even the EDNS \emph{signal} of understood algorithms~\cite{rfc6975}
saw little deployment, and RFC~7696 presumes endpoints that
negotiate~\cite{rfc7696}. Negotiation would also need a downgrade
defense: an EDNS signal is unauthenticated, so an on-path attacker could rewrite it to downgrade to a weaker algorithm.

\noindent\textbf{``Sign with everything'' is not free.} Operational guidance has
zones sign with \emph{all} advertized algorithms so any resolver finds one it can
validate~\cite{rfc6840}. Multi-algorithm zones inflate responses, expose to
fragmentation attacks~\cite{herzberg2013fragmentation}, and multiply the resolver's
cryptographic work~\cite{heftrig2024keytrap}. A 2025 cache-flushing attack abuses
oversized multi-algorithm signatures to cut a resolver's serving capacity to as
little as $6\%$~\cite{aygun2025laprad}.

\noindent\textbf{Stronger can mean weaker.} An unrecognized algorithm makes on the
order of $45\%$ of resolvers stop validating and fall back to insecure
resolution~\cite{heftrig2022servfail}, and an adversary can exploit the same
transition to downgrade a signed zone to \emph{insecure}~\cite{heftrig2023downgrading}.
Operators therefore stay on the algorithm the resolvers already handle, without
a way to move before the rest of the Internet does.

\begin{table}[t!]
\renewcommand*{\arraystretch}{0.7}
  \centering
  \small
  \setlength{\tabcolsep}{4pt}
  \begin{tabular}{@{}lcccccccc@{}}
    \toprule
    & \multicolumn{4}{c}{RSA} & \multicolumn{2}{c}{ECDSA} & \multicolumn{2}{c}{EdDSA}\\
    \cmidrule(lr){2-5}\cmidrule(lr){6-7}\cmidrule(lr){8-9}
    Population & 5 & 7 & 8 & 10 & 13 & 14 & 15 & 16\\
    \midrule
    Open resolvers & 99.9 & 100 & 100 & 100 & 98.4 & 98.4 & 85.1 & 21.8\\
    Ad-network     & 99.6 & 99.6 & 99.7 & 99.7 & 97.5 & 97.4 & 70.8 & 33.9\\
    \bottomrule
  \end{tabular}
  \caption{Algorithm support (\% of validators), collapses at modern EdDSA algos - our targets for prediction.}
  \label{tab:support}
  \vspace{-20pt}
\end{table}

\section{How Stuck Is Agility?}
\label{sec:measurement}
Our October 2026 census of DNSSEC deployment, run over DNS-over-HTTPS shows:

\noindent\textbf{Domains barely move.} Of the Tranco top-20k only $9.99\%$ of
domains are signed (DS and DNSKEY; in March 2024 we found $6.77\%$ of the top-1M),
and of the $1{,}437$ top-level domains $94.0\%$ are signed ($93.9\%$ in 2024).
Almost no zone exercises agility: $98.7\%$ of signed top-20k domains and $96.8\%$
of signed TLDs publish keys of a \emph{single} algorithm. Ed25519 appears in
$0.3\%$ of signed domains and three TLDs, Ed448 in none, while legacy RSA/SHA-1
(5, 7) persists in $3\%$ of signed domains and three TLDs despite
long-standing guidance to retire it~\cite{rfc8624,nist80081r3}, now a
formal deprecation~\cite{rfc9905}. In addition, 39 TLDs now publish DS and
DNSKEY records for both RSASHA256 and ECDSAP256 (dual-signed configuration).

\noindent\textbf{Resolvers are the obstacle.} $27.19\%$ of open resolvers from
port scans validate DNSSEC, as do the resolvers of $31.02\%$ of web clients we
reached through an ad network, in line with APNIC's ad-based
measurement~\cite{hustonApnicDnssec}. Among validating resolvers, all support the
RSA and ECDSA algorithms, but only $85.09\%$ support Ed25519~(15) and just
$21.78\%$ support Ed448~(16) (Table~\ref{tab:support}). This is the main obstacle to agility, and the motivation for a per-resolver decision.

\section{Infer, Don't Negotiate}
\label{sec:approach}
Our proposal replaces the missing negotiation with prediction on the
authoritative side.
A zone is signed with two algorithms. A \emph{capability oracle} predicts, per
query, which algorithm the resolver can validate and the nameserver responds with that one. Our unilateral inference guarantees a conservative selection, hence even a wrong answer does not expose the resolver to a downgrade below $a_c$.
Capability oracle can be instantiated with an off-the-shelf forest as in our earlier
poster~\cite{heftrig2021predictive} and passive fingerprinting
\cite{hao2013passivednsfp,fpdns,zalewski2014p0f,althouse2019ja3}.

\begin{figure}[t]
\centering
\begin{tikzpicture}[
  >=Stealth, font=\scriptsize, node distance=3.0mm and 4mm,
  rr/.style={draw, rounded corners, minimum height=5mm, align=center,
             inner sep=2.2pt, font=\scriptsize},
  cons/.style={rr, fill=black!4},
  mod/.style={rr, fill=black!12},
  lbl/.style={font=\scriptsize\itshape, text=black!60}]
  \node[rr, minimum width=56mm] (parent) {\texttt{org.} DNSKEY \;(signs the DS set)};
  \node[cons, below=4mm of parent.south, xshift=-20mm] (ds8) {DS$_{8}$ \texttt{example.org.}};
  \node[mod, below=4mm of parent.south, xshift=20mm] (ds16) {DS$_{16}$ \texttt{example.org.}};
  \node[cons, below=of ds8] (k8) {\texttt{example.org.}\\DNSKEY$_{8}$, RRSIG$_{8}$};
  \node[mod, below=of ds16] (k16) {\texttt{example.org.}\\DNSKEY$_{16}$, RRSIG$_{16}$};
  \node[cons, below=of k8] (a8) {\texttt{www} A, RRSIG$_{8}$};
  \node[mod, below=of k16] (a16) {\texttt{www} A, RRSIG$_{16}$};
  \draw[->] (parent.south) -- (ds8.north);
  \draw[->] (parent.south) -- (ds16.north);
  \draw[->] (ds8) -- (k8);  \draw[->] (ds16) -- (k16);
  \draw[->] (k8) -- (a8);   \draw[->] (k16) -- (a16);
  \node[lbl, below=0.6mm of a8] {conservative chain $a_c$};
  \node[lbl, below=0.6mm of a16] {modern chain $a_m$};
\end{tikzpicture}
\vspace{-10pt}
  \caption{Dual-signed zone exposes one chain of trust per algorithm
  (conservative $a_c{=}8$ and modern $a_m{=}16$). Each resolver follows the
  strongest chain it supports.}
  \label{fig:chain}
\end{figure}
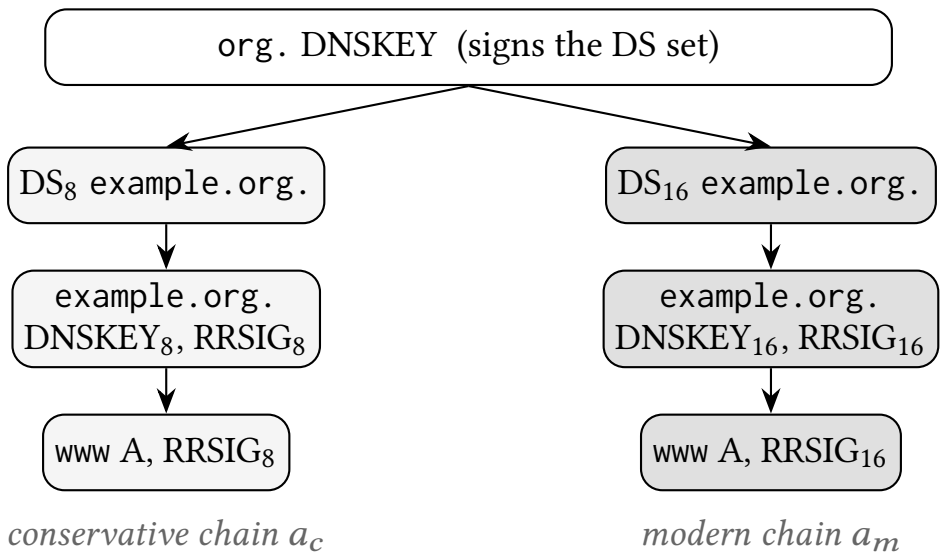

\noindent\textbf{Dual-signed zones.} The operator signs the zone with a
\emph{conservative} algorithm $a_c$ that validating resolvers must support (e.g.,
RSASHA256 or ECDSAP256, numbers 8/13~\cite{rfc8624,rfc9904}) and a
\emph{modern} algorithm $a_m$ they may not (e.g., Ed25519 or Ed448, 15/16), with
DNSKEY, RRSIG and a parent DS record (Fig.~\ref{fig:chain}). A resolver
that supports $a_m$ validates the modern chain, one that does not falls back to
$a_c$, and only one supporting \emph{neither} fails, which the choice of $a_c$
makes rare.

\noindent\textbf{The middlebox.} The prediction and selection are performed by a reverse-proxy \emph{middlebox} between the backend nameserver and the Internet. The
backend is unmodified and answers every query with signatures for \emph{both} $a_c$
and $a_m$; the middlebox asks the oracle whether the querier supports $a_m$ and on egress
\emph{strips} the de-selected algorithm's RRSIGs, forwarding a response signed only
with the selected $a_s$. All logic is in the middlebox, which can be deployed in a domain with no change to zone-signing tools, nameserver or resolvers.

\noindent\textbf{The response.} We keep all DS and DNSKEY records and RRSIGs over the DNSKEY set. For other record types we keep only the RRSIG
of the selected algorithm $a_s$ when the invariants of \S\ref{sec:security} permit
stripping for that querier, and the conservative RRSIG otherwise. Filtering can
apply to the queried records only (\emph{sigt}) or also to DNSKEY queries
(\emph{sigk}), and the zone can use a common signing key (\emph{csk}) or split
KSK/ZSK (\emph{ssk}). Filtering DNSKEY responses as well (sigk) costs up to 14 points of query success when $a_m$ is Ed448 (\S\ref{sc:feasibility}), which is why (I1) of \S\ref{sec:security} leaves DNSKEY material unfiltered. The key scheme changes query success by at most 3 points.

\section{Does It Work?}
\label{sec:feasibility}
We demonstrate feasibility experimentally, showing that support can be predicted, and availability is preserved.
\begin{figure}[t!]
  \centering
  \includegraphics[width=0.8\linewidth]{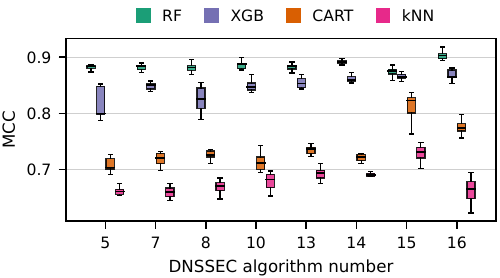}
  \vspace{-10pt}
  \caption{MCC per algo. and model over 10 query folds.
  RF leads for every
  algorithm, XGBoost close behind, with a wide margin over the non-ensemble baselines.}
  \label{fig:mcc}
\end{figure}
\subsection{Predicting support}
\label{sec:predicting}
\textbf{Data and models.} We label query features with ground-truth support
from three resolver populations: nine lab stacks (BIND9, Unbound, PowerDNS, Knot
Resolver, five Windows Server variants), open resolvers from port scans, and
$3{,}526$ validating resolvers of web clients reached through an ad
network~\cite{hustonApnicDnssec}. Each population resolves names under domains we
control, one zone signed exclusively with each of the eight algorithms in RFC~8624 \cite{rfc8624}. A query is labeled supported only when the
resolver validated that zone's algorithm, and insecure fallback counts as
unsupported. Each test zone carries deliberately invalid signatures, so a
resolver that validates its algorithm answers SERVFAIL and one that does not,
returns the record. Features come from the packets our nameservers receive:
the IP TTL, DF bit, ToS and length, the source address, its routed prefix, origin
AS and region, UDP length and source port, the DNS flags DO, CD and AD, the QTYPE
and the QNAME's 0x20 case, the EDNS version, buffer size, option count and the
presence of COOKIE and ECS options, and per-packet IP ID, DNS ID and checksums.
Predicting support is tabular classification over mixed categorical and numeric fields. We use off-the-shelf tree ensembles, a standard choice for such data~\cite{grinsztajn2022treebased}, because they need little tuning and expose feature importances, which \S\ref{sec:groundtruth} uses to check what the oracle relies on. A domain operator is free to choose any other classifier (\S\ref{sec:approach}). We compare Random Forests~\cite{breiman2001randomforests} and XGBoost~\cite{chen2016xgboost}, so agreement between bagging and boosting shows the result is not an artifact of one method, against a single CART tree~\cite{breiman1984cart}, $k$-NN and a majority-class dummy. We evaluate under
10-fold cross-validation and report the
MCC, which, unlike accuracy or $F_1$, stays near zero for a constant predictor under
class imbalance~\cite{chicco2020mcc}. We apply
SMOTE~\cite{chawla2002smote} oversampling and the median-importance feature selection to
the training fold only,
so neither can leak into the score. Each forest has
100 trees, the share of features tried per split (0.3 to 0.9) is set by a
randomized search with nested 3-fold cross-validation, and features below the
median importance are dropped.
The errors have different implications: positive means that the resolver validates the modern algorithm $a_m$. A false positive serves $a_m$ to a resolver that cannot validate it, hence it returns SERVFAIL. A false negative serves the conservative $a_c$ to a resolver that could have validated $a_m$: the query succeeds, but the migration to the stronger algorithm failed for that resolver. The decision threshold maximizes MCC on the training fold, which weighs both errors. Because a false positive affects availability, a deployment should raise the threshold until failures fall below a budget,
which we evaluate in \S\ref{sec:groundtruth} with a budget of 1\%.
\begin{table}[t!]
\renewcommand*{\arraystretch}{0.7}
  \centering
  \small
  \begin{tabular}{@{}llrrrrrr@{}}
    \toprule
    Algorithm & Model & TN & TP & FP & FN & $P$ & MCC\\
    \midrule
    rsasha512        & RF & 52\% & 43\% & 4\% & 2\% & 44\% & 0.89\\
    ecdsap256sha256  & RF & 52\% & 43\% & 4\% & 2\% & 44\% & 0.89\\
    ecdsap384sha384  & RF & 52\% & 43\% & 4\% & 2\% & 45\% & 0.89\\
    ed25519          & RF & 56\% & 38\% & 5\% & 1\% & 39\% & 0.88\\
    ed448            & RF & 82\% & 14\% & 2\% & 1\% & 16\% & 0.89\\
    rsasha1          & RF & 51\% & 44\% & 4\% & 1\% & 45\% & 0.89\\
    rsasha1nsec3sha1 & RF & 51\% & 43\% & 4\% & 2\% & 45\% & 0.89\\
    rsasha256        & RF & 51\% & 44\% & 4\% & 2\% & 45\% & 0.88\\
    \bottomrule
  \end{tabular}
  \caption{Best classifier per algorithm (test fold; cells are \% of test
  instances; positive = the resolver validates the algorithm). $P$ is
  the positive prevalence in the labeled query mix (TP${+}$FN before rounding). MCC $\geq 0.88$ and
  FP$\leq$$5\%$ throughout on query-level folds (unseen sessions:
  Table~\ref{tab:unseen}), including the rare Ed25519/Ed448.
  Rows that coincide have nearly equal support prevalence in the labeled mix and
  round to identical cells.}
  \label{tab:best}
\end{table}

\noindent\textbf{Results.} Random Forests are best for every algorithm, XGBoost a close
second, with a wide gap to the non-ensemble baselines (Fig.~\ref{fig:mcc}).
The best per-algorithm classifiers reach MCC$\geq0.88$ on query-level folds with false positives at
most $5\%$ of test queries (Table~\ref{tab:best}), including the rare Ed25519 and Ed448.
A false positive harms only resolvers that validate $a_c$ but not $a_m$.
A non-validating resolver simply
ignores signatures. The positive prevalence (column $P$) is a property
of the query mix, which over-represents validators: validating resolvers send
$44\%$ of the queries to our RSASHA256 control zone, while $27$-$31\%$ of resolvers
validate (\S\ref{sec:measurement}).

\subsection{Ground Truth and Unseen Clients}
\label{sec:groundtruth}
A resolver's software family is leaked in its queries, which is what passive
fingerprinting exploits~\cite{hao2013passivednsfp,fpdns}, but whether it validates
Ed448 also depends on build options and its crypto library, so two resolvers that
send identical queries can differ. We therefore test the oracle against
\emph{behavioral} ground truth, what a resolver demonstrably validates.

\noindent\textbf{Known operators.}
For Google, Cloudflare, Cisco OpenDNS and Neustar, the forest's out-of-fold predictions agree with direct tests for RSASHA256, Ed25519 and Ed448 in all 12 cases. Re-tested over DNS-over-HTTPS in October 2026, Google and Cloudflare validate nine Ed25519-only zones but treat the \texttt{.no} registry's Ed448 test zone as insecure (Cloudflare: EDE 1), while Cisco OpenDNS validates both, as the forest predicts. Since these operators appear in training, both checks show that our labels are right and that the forest has learned these operators. To show that it predicts resolvers it has not seen, we measure with the grouped folds: on unseen queries MCC is 0.70 for Ed25519 and 0.47 for Ed448 (Table \ref{tab:unseen}), and with a 1\% failure budget serving Ed448 fails for 1\% of queries from validating resolvers.

\noindent\textbf{What the forest uses.} Permutation importance reveals which features influence the forest’s predictions.
For Ed25519 the strongest feature is the EDNS buffer size ($0.35$), a default that
resolver software sets and has changed across versions. Summed over the DNS and
EDNS fields the drop is $0.38$, against $0.27$ for the identity features, and the
IP TTL, which the operating system sets, adds $0.15$. For Ed448 the identity
features dominate ($0.74$, the AS alone $0.56$), followed by the IP TTL ($0.23$) and
the buffer size ($0.16$). The forest thus tracks the software where support
follows the software, as for Ed25519, and falls back on which networks run capable
resolvers where support depends on build options, as for Ed448. The randomized
per-packet fields carry $0.08$, mostly through the IP checksum, computed over the source address, TTL and IP ID.
Retrained without these
fields, the forest still reaches MCC $0.85$-$0.88$ on query-level folds ($0.87$-$0.90$
with them in the same re-run) and does better on unseen sessions, $0.72$ for Ed25519
and $0.58$ for Ed448 against $0.70$ and $0.47$. These fields help the trees memorize
networks already seen.%
\begin{table}[t!]
\renewcommand*{\arraystretch}{0.7}
  \centering
  \setlength{\tabcolsep}{5pt}
  \begin{tabular}{@{}lrr@{}}
    \toprule
    & Ed25519 & Ed448\\
    \midrule
    MCC, query-level folds          & $0.89$ & $0.90$\\
    MCC, unseen source addresses    & $0.70$ & $0.58$\\
    MCC, unseen sessions            & $0.70$ & $0.47$\\
    \quad without identity features & $0.64$ & $0.38$\\
    \quad identity features only    & $0.69$ & $0.57$\\
    MCC, unseen routed prefixes     & $0.49$ & $0.26$\\
    \midrule
    Failures, $a_m$ served to all       & $9.2\%$ & $54.5\%$\\
    Failures / reach, MCC threshold     & $2.1\%$ / $83\%$ & $2.1\%$ / $56\%$\\
    Failures / reach, $1\%$ budget      & $1.0\%$ / $46\%$ & $1.0\%$ / $49\%$\\
    \bottomrule
  \end{tabular}
  \caption{RF as oracle on sessions, addresses and prefixes absent from training
  (10 grouped folds per split). Failures: share of queries from RSASHA256-validators that get $a_m$ but cannot validate it. Reach: share of the validators of
  $a_m$ that receive it.}%
  \vspace{-15pt}
  \label{tab:unseen}
\end{table}

\noindent\textbf{What each split measures.} Query-level folds split individual queries at random, so a test query usually comes from a resolver the forest has already seen: 94\%–96\% of test queries come from source addresses that also appear in training. These folds therefore measure how well the forest predicts known resolvers. That is the situation of a nameserver that retrains regularly on its own traffic, as long as most resolvers that query it keep coming back.
Grouped folds measure networks the forest has not
seen. Every
query name carries the token of the client session that triggered it, so we split
by session, by source address and by routed prefix. No group contributes to
both training and test (Table~\ref{tab:unseen}).
One resolver can use many addresses, so address-disjoint folds are
optimistic; a held-out prefix removes whole kinds of resolvers, so prefix-disjoint
folds are pessimistic, and sessions share resolvers ($65$-$69\%$ of test queries
still come from addresses seen in training). On unseen sessions MCC is
$0.61$-$0.65$ for RSA and ECDSA, $0.70$ for Ed25519 and $0.47$ for Ed448, inside
the range the two bounds span. The gap to the query-level score bounds from above how much
the forest relies on networks it has seen. With few large groups the folds also
vary (standard deviation $0.18$ for Ed448 on sessions). On new sessions the
identity features (address, prefix, AS, region) alone do as well as all features
or better, because large resolvers recur across clients. Without them, Ed25519
keeps MCC $0.64$, a signal carried by the queries and not by who
sends them.

\noindent\textbf{Serving costs.} MCC weighs both errors alike, but only a
validator of $a_c$ can fail on a modern answer. Among queries from sessions that
validate RSASHA256 (most of their control queries fail on the invalid zone), serving Ed448 to everyone fails for $54.5\%$. The forest, on
sessions it has never seen, fails for $2.1\%$ and reaches $56\%$ of the validators
that support Ed448. A failure budget of $1\%$, set on the training folds and frozen
before testing, holds on average over the test folds ($1\%$, standard deviation
$1.1$ points) and still reaches
$49\%$ of them; within RSASHA256-validating sessions, $95\%$ of the queries it serves Ed448 to,
originate from resolvers that validate it.

\subsection{Feasibility Evaluation on the Internet}\label{sc:feasibility}
\begin{figure}[t!]
  \centering
  \includegraphics[width=0.9\linewidth]{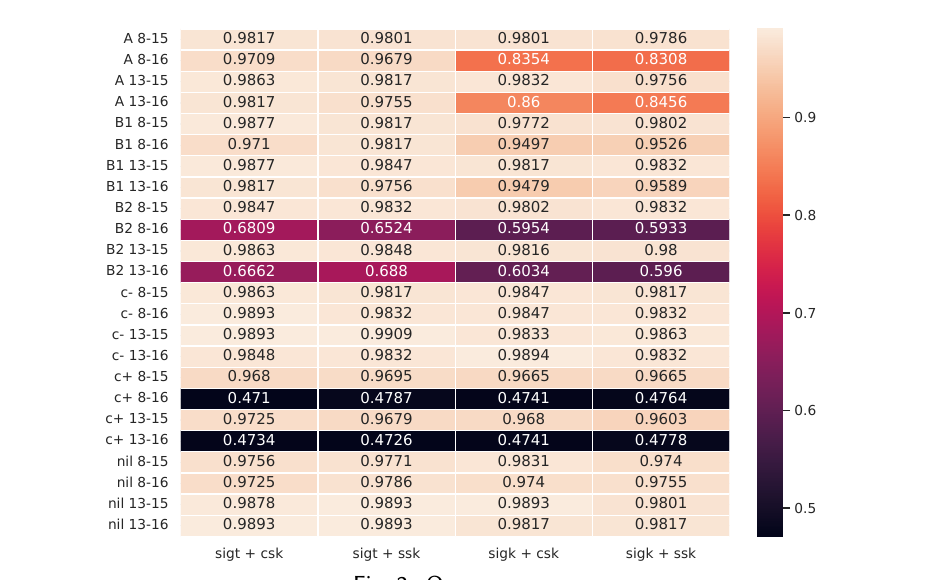}
  \vspace{-17pt}
  \caption{Query success across model configurations (rows) and key scheme/filter
  placement (columns). Most configurations are near the $\sim$0.98 baseline;
  \emph{sigk} and aggressive modern-only selection degrade.}
  \label{fig:qs}
\end{figure}

We measured 10M open-resolver addresses, resolving names under domains we control, and compared query-success rates across signing strategies and filter placements (Fig.~\ref{fig:qs}). Rows combine three trained
models ($A$, $B1$, $B2$). $A$ uses the query features of \S\ref{sec:predicting}, $B2$
only features that encode each query's membership in clusters of similar queries,
and $B1$ uses both, a constant-positive baseline $c{+}$ (always $a_m$; an
upper bound on false-positive damage), a constant-negative $c{-}$, and
\emph{nil}, which serves both algorithms unfiltered (the same zone \emph{without}
our mechanism). Columns vary the $a_c/a_m$ pair, the key scheme (csk/ssk), and
the filter placement (sigt/sigk). An inference-driven zone reaches up to $98.77\%$ query success, close to
that of an \emph{unsigned} domain ($99.08\%$) and an RSASHA256-only domain ($98.64\%$). The
same zone without the filter (\emph{nil}) reaches $98.93\%$, within run-to-run
variation.
\emph{nil} is the availability ceiling, determined by capable resolvers that can validate dual-signed zones without our mechanism.\\
\begin{table}[t!]
  \centering
  \renewcommand*{\arraystretch}{0.7}
  \centering
  \setlength{\tabcolsep}{6pt}
  \begin{tabular}{@{}lrr@{}}
    \toprule
    Algorithm & RRSIG sig. & DNSKEY key\\
    \midrule
    RSASHA256 (8)   & 256 & 260\\
    ECDSAP256 (13)  & 64  & 64\\
    ECDSAP384 (14)  & 96  & 96\\
    Ed25519 (15)    & 64  & 32\\
    Ed448 (16)      & 114 & 57\\
    \midrule
    ML-DSA-44       & 2420 & 1312\\
    Falcon-512      & 752  & 897\\
    SPHINCS\textsuperscript{+}-128s & 7856 & 32\\
    \bottomrule
  \end{tabular}
  \caption{%
  DNSSEC sizes (bytes). The lower block gives post-quantum (pq). Stripping the de-selected RRSIG saves its signature size per RRset: a few
  bytes for an all-ECC pair, hundreds for an RSA $a_c$, kbytes for pq $a_m$.}
  \label{tab:sizes}
\end{table}
\noindent\textbf{What does filtering offer beyond \emph{nil}?} Notably a smaller response: each signed RRset carries one signature instead of two.
\emph{Size}: dropping an RSASHA256 signature frees $256$\,bytes per RRset against
the UDP/MTU limit that drives fragmentation and
amplification~\cite{rfc6891,vanrijswijk2014ddos}, and a post-quantum $a_m$ frees
kilobytes (Table~\ref{tab:sizes}), often the difference between a UDP answer and a
forced TCP fallback. \emph{Attack surface}: the resolver holds one algorithm's
material, so it cannot be driven into KeyTrap-style
downgrade~\cite{heftrig2024keytrap}. The
``sign-with-everything'' zone we measure has far worse availability ($91.28\%$)
and the slowest latency. \emph{Migration}: \emph{nil} must always serve $a_c$,
whereas inference makes the per-resolver decision, so the operator can
count served-modern answers and
the failures they cause, and retire $a_c$ once probes of
the resolvers show that they too validate $a_m$
(\S\ref{sec:security}).
Inference is the only option that provides availability, shrinks the response, \emph{and} yields a retirement signal.
The placement and scope of inference affect the result:
DNSKEY material must stay unfiltered (\S\ref{sec:security}). Per-query inference adds
little delay: response times track the unsigned and single-algorithm baselines
(most within $\sim$1\,s). Only the sign-with-everything zone is slower.

\subsection{Caching and Shared Resolvers}
\label{sec:caching}
DNS uses shared caches: a validator replays the RRset it
receives to other clients. In the common topology the querier \emph{is} the
validator, serving non-validating stubs (CD$=0$), so the resolver we predict is the
one the cached entry must match. The risk is a \emph{forwarder} that
caches without validating, in front of \emph{heterogeneous} downstream validators
with weaker support. Such structures are
common~\cite{randall2020trufflehunter,schomp2013clientside}: $>90\%$ of forwarding
resolvers sit behind under $5\%$ of the resolvers~\cite{xu2023centrality}, and most
resolvers cache DNSSEC records without
validating~\cite{chung2017longitudinal,nosyk2024guardians}. The invariants of
\S\ref{sec:security} cover this case: predict on the node that sets DO and
validates, bias forwarder-like queriers to $a_c$, use EDNS Client
Subnet~\cite{rfc7871} only as a tie-breaker, and keep the conservative RRSIG on
every RRset a downstream validator might re-serve, including the NSEC/NSEC3 proofs \cite{rfc8198}.

\section{Security Against Downgrade}
\label{sec:security}
Negotiated protocols are the classic target of downgrade attacks~\cite{bhargavan2016downgrade,beurdouche2015messy}, and TLS detects tampering by authenticating the handshake transcript~\cite{rfc8446}. Inference has no transcript: its inputs are unauthenticated query fields. We therefore state a floor guarantee against DNSSEC's standard on-path adversary and a weak off-path adversary, which is not based on input authenticity.

\noindent\textbf{Spoofable inputs.} The oracle's inputs
are unauthenticated, and even an off-path adversary
can forge DNS packets~\cite{man2020saddns,herzberg2013fragmentation}, so an
attacker can craft queries that steer the
prediction~\cite{apruzzese2023adversarial,sadeghzadeh2021advtraffic}. We make that steering harmless.

\noindent\textbf{What an attacker gains.} A \emph{false positive} (modern
predicted but unsupported) yields a response the resolver cannot validate, SERVFAIL: DoS an on-path attacker can already cause. Prediction state must
therefore be uncached or unforgeable, or one spoofed query could make that DoS
persistent. A \emph{false negative} serves the conservative $a_c$, which
validating resolvers must support. Neither drops the zone \emph{below} $a_c$, the
dual of the resolver-side downgrade of~\cite{heftrig2023downgrading}, where the
adversary strips DNSSEC to \emph{insecure}.

\noindent\textbf{A conditional floor guarantee.} Invariants:
\textbf{(I1)} The parent always publishes a valid conservative DS and inference is
\emph{never} applied to DS or DNSKEY material, so the DNSKEY set keeps the
conservative key and a conservative RRSIG (this is why filtering DNSKEY queries,
\emph{sigk}, collapses availability, \S\ref{sec:feasibility}). \textbf{(I2)} Every
signed RRset a validator may see (answers, wildcards, and NSEC/NSEC3 denial proofs,
\emph{including those re-served from a shared cache}, \S\ref{sec:caching}) keeps at
least the conservative RRSIG unless the recipient is predicted to be both modern-safe
\emph{and} a terminal validator with homogeneous cache scope. A re-serving
forwarder, or any querier we cannot confidently place, gets the conservative
RRSIG. \textbf{(I3)} $a_c$ is a currently-strong mandatory-to-implement algorithm.
\textbf{(I4)} Prediction state is not settable by a forged query. \textbf{(I5)} The
conservative RRSIG is stripped only for a source whose address has been confirmed
by a completed DNS Cookie or TCP exchange~\cite{rfc7873}, so an off-path spoofed
query~\cite{man2020saddns} cannot trigger a downgrade. The same TC-to-TCP
escalation POPS uses against poisoning shows this gate is server-side and
unilateral~\cite{afek2025pops}, at the cost that the first, unconfirmed query from
a source is served conservatively.

In invariant (I2), mixing NSEC and NSEC3 denial within a zone is
insecure, and five resolvers and a forwarder cached the misleading
proof~\cite{zhang2025dnssecverif}. Placement, whether a querier validates itself, is probed, without relying on spoofable query bits: a validator resolves a correct name and rejects deliberately misconfigured ones \cite{nosyk2024guardians}.
Its failure modes
(topology drift, anycast, hidden downstreams) are treated conservatively and raise only the fallback rate.

\noindent\textbf{Safety does not rely on prediction accuracy.} Because (I1)-(I5)
hold for \emph{every} prediction of the oracle, a wrong, drifted, or
adversarially evaded prediction costs at most a fallback to $a_c$, which impacts only availability. Evasion by input
shaping~\cite{apruzzese2023adversarial,sadeghzadeh2021advtraffic} thus stays inside
the DoS threat model we already accept, and the predictor need not be
adversarially robust for the mechanism to be \emph{safe}. Its accuracy is an
\emph{availability} property, which \S\ref{sec:groundtruth} quantifies on
unseen client sessions.

\emph{Claim.} If (I1)-(I5) hold and validators fail closed on modern-only answers
they cannot verify, then for every adversary strategy the forced state is
availability loss or fallback to $a_c$, but not below $a_c$: the mechanism is
\emph{downgrade resilient}~\cite{bhargavan2016downgrade}.
The fail-closed premise is what the DNSSEC standard requires.
A modern-only answer is an
ordinary single-algorithm signed answer, and a validator that cannot build a chain
must return SERVFAIL, not insecure~\cite{rfc4035}. A resolver drops to insecure
only when it supports \emph{none} of a zone's DS algorithms~\cite{rfc6840}. (I1)
always publishes a conservative DS it does support, so a missing $a_c$ RRSIG is
bogus, not insecure, which resolves the tension with \S\ref{sec:deadlock}.
RFC~6840's mandatory-algorithm rules bind signers, not validators, so no validator
rejects an answer for a missing algorithm's signature~\cite{rfc6840}.
Single-RRSIG validation is also the common path: about $99\%$ of signed zones
use one algorithm (\S\ref{sec:measurement}). What remains is to confirm that no
resolver version regresses from this behavior, including under aggressive NSEC
re-use~\cite{rfc8198}.

The fallback rate is bounded by ecosystem base rates. With $\sim$27-31\% of
resolvers validating (\S\ref{sec:measurement}) and $85\%$ of those supporting
Ed25519 (far fewer Ed448, Table~\ref{tab:support}), at most $\sim$23\% of queries
can be served Ed25519 today and $\sim$6-11\% Ed448; the placement and
authentication gates only lower these bounds. Every fallback is safe, and the
served-modern share rises with adoption. That share is not the signal to
retire $a_c$: an oracle that answers ``modern'' to everyone maximizes it, and one
that answers it only to capable resolvers sees no failures while the others stay
on the floor. Retirement requires evidence about the resolvers still served $a_c$:
probes with test zones signed with $a_m$ alone, as in \S\ref{sec:measurement}.%

\noindent\textbf{Attacks on the model.} Membership
inference~\cite{shokri2017membership} and model
extraction~\cite{gong2020modelextraction} expose no signing secret. The concern is
\emph{data poisoning}~\cite{goldblum2023datasetsecurity}, an adversary corrupting
the features or labels we collect. By the decoupling above, even a poisoned model
cannot force a state below $a_c$, so poisoning is an availability attack. De-selection also blunts the KeyTrap~\cite{heftrig2024keytrap} and
cache-flushing attacks, where LAPRAD inflates a $449$-byte response into
$65$\,KB~\cite{aygun2025laprad}.

\section{Generalizing Unilateral Inference}
\label{sec:discussion}
``Infer, don't negotiate'' requires four preconditions (Table~\ref{tab:reach}):
(1)~capability differs across peers, (2)~negotiation is undeployable because both
ends must change at once~\cite{rfc7696}, (3)~one party can serve several variants
and select per peer, and (4)~a safe default exists, so a wrong guess degrades to a
floor. DNSSEC satisfies all four. In addition to DNSSEC, other protocols can also benefit from unilateral inference. We provide examples for selected systems (Table~\ref{tab:reach}).

\emph{DKIM:} RFC~8463 obliges DKIM verifiers to implement Ed25519, yet tells signers they ``can
add multiple signatures that use old and new signing algorithms''~\cite{rfc8463},
DKIM's sign-with-everything~\cite{rfc6376}. A sender that signs per
destination domain could keep RSA as its floor and add Ed25519 only where it
predicts a capable verifier. Forwarding and mailing lists take the role of the
shared caches of (I2).

\emph{Software-update repositories:} when a server hands each client a signed object, the Update Framework (TUF) metadata may carry
several signatures, a role requires only a threshold of them, and TUF ``is not
restricted to any particular signature schemes''~\cite{tufspec,samuel2010survivable}.
If each algorithm's keys alone meet the threshold, a repository can sign with a
classical and a post-quantum key and serve each client only the signatures it
verifies. The client names its software in the User-Agent, which servers already
use to ``tailor responses to avoid particular user agent
limitations''~\cite{rfc9110}, and mirrors and CDNs take the role of the shared
caches of (I2).

\emph{OCSP} has standardized the pattern: a responder may select ``the
signature algorithm used to sign the OCSPRequest'', and otherwise ``a mandatory
or recommended signature algorithm''~\cite{rfc6960}, which is inference with a
floor. An S/MIME sender can sign per recipient, since the SMIMECapabilities
attribute of earlier messages lists the ``signature algorithms'' a peer
handles~\cite{rfc8551}, a hint like DAU.

\emph{RPKI}
would operate two parallel
hierarchies, one per algorithm suite, whose products ``SHOULD be stored at
independent publication points''~\cite{rfc6916}. A repository Server would publish instances of each object signed with different algorithms.
A relying party (RP) that fetches objects from a repository
hosting both suites thus would have to download both, a cost that grows with post-quantum
signatures. A server that knew which suite an RP validates could hand it only the signed objects belonging to that suite (its CA certificates, manifests, CRLs and ROAs) and the old
suite, as the floor, to any RP it cannot place.
RRDP recommends that RPs send a
User-Agent header naming their software, since it is ``useful to track
capabilities of Relying Parties''~\cite{rfc8182}, and HTTPS carries it. The same
log gives the procedure the retirement signal it lacks: its timetable fixes the
phase dates in advance, and ``the timetable MUST be reissued'' if ``many RPs might
not be ready''~\cite{rfc6916}.

\section{Can Hints Replace Inference?}
Any hint a DNS resolver sends about its algorithms faces general obstacles. RFC~6975 lets a validating
resolver list the algorithms it understands in an EDNS option
(DAU)~\cite{rfc6975}. None of the 347{,}962 labeled queries from 9{,}737 resolvers in our data carries it, and the RFC rules out our use: the options
``MUST NOT trigger any special processing (e.g., RRSIG filtering in responses) on the server side''~\cite{rfc6975}. \emph{Deployment:} a hint helps only once resolvers send it by default. The resolvers that matter most are the old ones that are never updated and do not implement any newly deployed algorithm, hence they will not send it. This use case is exactly where inference is needed most. \emph{Authentication:} DNSSEC does not sign queries, so an off-path attacker can forge a hint and an on-path one can strip or rewrite it. Further problems include privacy, e.g., the list can identify the validator; interoperability with intermediate resolvers, e.g., a forwarder sends the union of its own and its client's list, possibly with algorithms the resolver does not validate.
Hints therefore leave (I1)–(I5) unchanged.

The same obstacles recur in other systems. A hint can be forged  and deployment and interpretation challenges also remain: old peers send no hint, an S/MIME list is ``a partial list'', a User-Agent names software rather than its configuration, and every list fingerprints its sender.

\begin{table}[t]
  \renewcommand*{\arraystretch}{0.7}
  \centering
  \setlength{\tabcolsep}{2.4pt}
  \begin{tabular}{@{}lcccc@{}}
    \toprule
    Migration & (1) & (2) & (3) & (4) \\
    \midrule
    DNSSEC, RSA/ECDSA $\rightarrow$ EdDSA & $\checkmark$ & $\checkmark$ & $\checkmark$ & $\checkmark$ \\
    DNSSEC, classical $\rightarrow$ PQ    & $\checkmark$ & $\checkmark$ & $\checkmark$ & $\checkmark$ \\
    DKIM, RSA $\rightarrow$ Ed25519       & $\checkmark$ & $\checkmark$ & $\checkmark$ & $\checkmark$\\
    Update signing (TUF)            & $\checkmark$ & $\checkmark$   & $\checkmark$ & $\checkmark$ \\
    OCSP responses                  & $\checkmark$ & $\checkmark$   & $\checkmark$ & $\checkmark$ \\
    S/MIME signatures               & $\checkmark$ & $\checkmark$   & $\checkmark$ & $\checkmark$ \\
    RPKI, RRDP repository        & $\checkmark$ & $\checkmark$  & $\checkmark$  & $\checkmark$ \\
    \bottomrule
  \end{tabular}
  \caption{Preconditions (1)-(4) of \S\ref{sec:discussion}.}
  \vspace{-10pt}
  \label{tab:reach}
\end{table}

\section{Related Work}
\label{sec:related}
\noindent\textbf{Agility and negotiation.} Measurements document slow, skewed
adoption and the hazards of changing cryptographic material at
scale~\cite{chung2017longitudinal,muller2019roll}. \emph{Negotiation} has both ends
agree on an algorithm~\cite{herzberg2014less,herzberg2015cipher,rfc7696,rfc8624}, including for post-quantum DNSSEC~\cite{shrishak2021negotiate}; \emph{global
measurement}, for example by the Root
Canary~\cite{vanrijswijk2017rootcanary}, observes capability but does not act. Whereas our preliminary poster \cite{heftrig2021predictive} explored ML-based capability prediction, this work develops a pipeline for unilateral algorithm selection, with an explicit security architecture that separates downgrade protection from prediction accuracy,
while treating the capability oracle as a replaceable component that can use different inference methods or classifiers.

\noindent\textbf{Post-quantum.} PQ schemes fit heavier algorithms into DNS by
request- and \texttt{QNAME}-based fragmentation~\cite{goertzen2023arrf,rawat2024qbf},
on-the-fly signing~\cite{gentosuela2025coredns,lee2025pqdns}, or dual
classical-plus-PQ signatures~\cite{shah2024doublesigned}; TLD-scale study reports
the same pressure against the 1232-byte UDP buffer, with only Falcon-512 close to
deployable~\cite{mallick2026pqstatus} (sizes in Table~\ref{tab:sizes}). All hand
every resolver the same large response, and those without a downgrade exposure need
resolver-side support. Unilateral inference does not require changes at the resolver.

\section{Conclusion}
\label{sec:conclusion}
A decade of negotiation proposals could not move DNSSEC off its weakest
algorithm. A nameserver can instead \emph{infer} the strongest algorithm a resolver
accepts and serve it unilaterally. The unilateral inference ensures agility whatever
the capability oracle answers, and an off-the-shelf forest is already a usable
oracle: on unseen client sessions, Ed448 reaches half of the queries from its
capable validators at $1\%$ failures. Availability stays at the dual-signed
ceiling while responses shrink and a migration path opens.

\begin{acks}
This research work was supported by the National Research Center for Applied
Cybersecurity ATHENE. ATHENE is funded jointly by the German Federal Ministry of
Research, Technology and Space and the Hessian Ministry of Science and Research,
Arts and Culture.
This work has been partially funded by the FWF Austrian Science Fund, Project
reference I-6653, as part of the EU CHIST-ERA-2022-SPiDDS-02 project
\emph{GRAPHS4SEC}.
This work has been partially funded by University of Vienna, UniVie Doctoral
School Computer Science, Vienna, Austria.
Supported by the German Research Foundation (DFG), Schwerpunktprogramm SPP 2378 -
ReNO-2 (grant 511099228), 2025-2029.
\end{acks}

\bibliographystyle{ACM-Reference-Format}
\bibliography{references}

\begin{thebibliography}{69}


\ifx \showCODEN    \undefined \def \showCODEN     #1{\unskip}     \fi
\ifx \showISBNx    \undefined \def \showISBNx     #1{\unskip}     \fi
\ifx \showISBNxiii \undefined \def \showISBNxiii  #1{\unskip}     \fi
\ifx \showISSN     \undefined \def \showISSN      #1{\unskip}     \fi
\ifx \showLCCN     \undefined \def \showLCCN      #1{\unskip}     \fi
\ifx \shownote     \undefined \def \shownote      #1{#1}          \fi
\ifx \showarticletitle \undefined \def \showarticletitle #1{#1}   \fi
\ifx \showURL      \undefined \def \showURL       {\relax}        \fi
\providecommand\bibfield[2]{#2}
\providecommand\bibinfo[2]{#2}
\providecommand\natexlab[1]{#1}
\providecommand\showeprint[2][]{arXiv:#2}

\bibitem[Afek et~al\mbox{.}(2025)]%
        {afek2025pops}
\bibfield{author}{\bibinfo{person}{Yehuda Afek}, \bibinfo{person}{Harel
  Berger}, {and} \bibinfo{person}{Anat Bremler-Barr}.}
  \bibinfo{year}{2025}\natexlab{}.
\newblock \bibinfo{title}{{POPS}: From History to Mitigation of {DNS} Cache
  Poisoning Attacks}.
\newblock \bibinfo{howpublished}{arXiv preprint arXiv:2501.13540}.
\newblock


\bibitem[Althouse et~al\mbox{.}(2019)]%
        {althouse2019ja3}
\bibfield{author}{\bibinfo{person}{John Althouse}, \bibinfo{person}{Jeff
  Atkinson}, {and} \bibinfo{person}{Josh Atkins}.}
  \bibinfo{year}{2019}\natexlab{}.
\newblock \bibinfo{title}{{TLS} Fingerprinting with {JA3} and {JA3S}}.
\newblock \bibinfo{howpublished}{Salesforce Engineering,
  \url{https://github.com/salesforce/ja3}}.
\newblock


\bibitem[Apruzzese et~al\mbox{.}(2023)]%
        {apruzzese2023adversarial}
\bibfield{author}{\bibinfo{person}{Giovanni Apruzzese},
  \bibinfo{person}{Hyrum~S. Anderson}, \bibinfo{person}{Savino Dambra},
  \bibinfo{person}{David Freeman}, \bibinfo{person}{Fabio Pierazzi}, {and}
  \bibinfo{person}{Kevin~A. Roundy}.} \bibinfo{year}{2023}\natexlab{}.
\newblock \showarticletitle{``Real Attackers Don't Compute Gradients'':
  Bridging the Gap Between Adversarial {ML} Research and Practice}. In
  \bibinfo{booktitle}{\emph{2023 IEEE Conference on Secure and Trustworthy
  Machine Learning (SaTML)}}.
\newblock
\newblock
\shownote{arXiv:2212.14315}.


\bibitem[Arends et~al\mbox{.}(2005)]%
        {rfc4035}
\bibfield{author}{\bibinfo{person}{Roy Arends}, \bibinfo{person}{Rob Austein},
  \bibinfo{person}{Matt Larson}, \bibinfo{person}{Dan Massey}, {and}
  \bibinfo{person}{Scott Rose}.} \bibinfo{year}{2005}\natexlab{}.
\newblock \bibinfo{title}{Protocol Modifications for the {DNS} Security
  Extensions}.
\newblock \bibinfo{howpublished}{RFC 4035, IETF}.
\newblock
\href{https://doi.org/10.17487/RFC4035}{doi:\nolinkurl{10.17487/RFC4035}}


\bibitem[Arends and Schlyter({[n.\,d.]})]%
        {fpdns}
\bibfield{author}{\bibinfo{person}{Roy Arends} {and} \bibinfo{person}{Jakob
  Schlyter}.} \bibinfo{year}{[n.\,d.]}\natexlab{}.
\newblock \bibinfo{title}{fpdns: {DNS} Server Fingerprinting Tool}.
\newblock \bibinfo{howpublished}{DNS-OARC,
  \url{https://github.com/kirei/fpdns}}.
\newblock
\newblock
\shownote{Accessed 2026}.


\bibitem[Aygun et~al\mbox{.}(2025)]%
        {aygun2025laprad}
\bibfield{author}{\bibinfo{person}{R.~Can Aygun}, \bibinfo{person}{Yehuda
  Afek}, \bibinfo{person}{Anat Bremler-Barr}, {and} \bibinfo{person}{Leonard
  Kleinrock}.} \bibinfo{year}{2025}\natexlab{}.
\newblock \showarticletitle{{LAPRAD}: {LLM}-Assisted Protocol Attack
  Discovery}. In \bibinfo{booktitle}{\emph{IFIP Networking Conference (IFIP
  Networking)}}.
\newblock
\newblock
\shownote{arXiv:2510.19264}.


\bibitem[Beurdouche et~al\mbox{.}(2015)]%
        {beurdouche2015messy}
\bibfield{author}{\bibinfo{person}{Benjamin Beurdouche},
  \bibinfo{person}{Karthikeyan Bhargavan}, \bibinfo{person}{Antoine
  Delignat-Lavaud}, \bibinfo{person}{C{\'e}dric Fournet},
  \bibinfo{person}{Markulf Kohlweiss}, \bibinfo{person}{Alfredo Pironti},
  \bibinfo{person}{Pierre-Yves Strub}, {and} \bibinfo{person}{Jean~Karim
  Zinzindohoue}.} \bibinfo{year}{2015}\natexlab{}.
\newblock \showarticletitle{A Messy State of the Union: Taming the Composite
  State Machines of {TLS}}. In \bibinfo{booktitle}{\emph{2015 IEEE Symposium on
  Security and Privacy (SP)}}. \bibinfo{pages}{535--552}.
\newblock
\href{https://doi.org/10.1109/SP.2015.39}{doi:\nolinkurl{10.1109/SP.2015.39}}


\bibitem[Bhargavan et~al\mbox{.}(2016)]%
        {bhargavan2016downgrade}
\bibfield{author}{\bibinfo{person}{Karthikeyan Bhargavan},
  \bibinfo{person}{Christina Brzuska}, \bibinfo{person}{C{\'e}dric Fournet},
  \bibinfo{person}{Matthew Green}, \bibinfo{person}{Markulf Kohlweiss}, {and}
  \bibinfo{person}{Santiago Zanella-B{\'e}guelin}.}
  \bibinfo{year}{2016}\natexlab{}.
\newblock \showarticletitle{Downgrade Resilience in Key-Exchange Protocols}. In
  \bibinfo{booktitle}{\emph{2016 IEEE Symposium on Security and Privacy (SP)}}.
  \bibinfo{pages}{506--525}.
\newblock
\href{https://doi.org/10.1109/SP.2016.37}{doi:\nolinkurl{10.1109/SP.2016.37}}


\bibitem[Breiman(2001)]%
        {breiman2001randomforests}
\bibfield{author}{\bibinfo{person}{Leo Breiman}.}
  \bibinfo{year}{2001}\natexlab{}.
\newblock \showarticletitle{Random Forests}.
\newblock \bibinfo{journal}{\emph{Machine Learning}} \bibinfo{volume}{45},
  \bibinfo{number}{1} (\bibinfo{year}{2001}), \bibinfo{pages}{5--32}.
\newblock
\href{https://doi.org/10.1023/A:1010933404324}{doi:\nolinkurl{10.1023/A:1010933404324}}


\bibitem[Breiman et~al\mbox{.}(1984)]%
        {breiman1984cart}
\bibfield{author}{\bibinfo{person}{Leo Breiman}, \bibinfo{person}{Jerome~H.
  Friedman}, \bibinfo{person}{Richard~A. Olshen}, {and}
  \bibinfo{person}{Charles~J. Stone}.} \bibinfo{year}{1984}\natexlab{}.
\newblock \bibinfo{booktitle}{\emph{Classification and Regression Trees}}.
\newblock \bibinfo{publisher}{Wadsworth}.
\newblock


\bibitem[Bruijnzeels et~al\mbox{.}(2017)]%
        {rfc8182}
\bibfield{author}{\bibinfo{person}{Tim Bruijnzeels}, \bibinfo{person}{Oleg
  Muravskiy}, \bibinfo{person}{B. Weber}, {and} \bibinfo{person}{Rob Austein}.}
  \bibinfo{year}{2017}\natexlab{}.
\newblock \bibinfo{title}{The {RPKI} Repository Delta Protocol ({RRDP})}.
\newblock \bibinfo{howpublished}{RFC 8182, IETF}.
\newblock
\href{https://doi.org/10.17487/RFC8182}{doi:\nolinkurl{10.17487/RFC8182}}


\bibitem[Cappos et~al\mbox{.}(2026)]%
        {tufspec}
\bibfield{author}{\bibinfo{person}{Justin Cappos},
  \bibinfo{person}{Trishank~Karthik Kuppusamy}, \bibinfo{person}{Joshua Lock},
  \bibinfo{person}{Marina Moore}, {and} \bibinfo{person}{Lukas P{\"u}hringer}.}
  \bibinfo{year}{2026}\natexlab{}.
\newblock \bibinfo{title}{The Update Framework Specification, Version 1.0.37}.
\newblock
  \bibinfo{howpublished}{\url{https://theupdateframework.github.io/specification/latest/}}.
\newblock


\bibitem[Chawla et~al\mbox{.}(2002)]%
        {chawla2002smote}
\bibfield{author}{\bibinfo{person}{Nitesh~V. Chawla}, \bibinfo{person}{Kevin~W.
  Bowyer}, \bibinfo{person}{Lawrence~O. Hall}, {and} \bibinfo{person}{W.~Philip
  Kegelmeyer}.} \bibinfo{year}{2002}\natexlab{}.
\newblock \showarticletitle{{SMOTE}: Synthetic Minority Over-sampling
  Technique}.
\newblock \bibinfo{journal}{\emph{Journal of Artificial Intelligence Research}}
   \bibinfo{volume}{16} (\bibinfo{year}{2002}), \bibinfo{pages}{321--357}.
\newblock


\bibitem[Chen and Guestrin(2016)]%
        {chen2016xgboost}
\bibfield{author}{\bibinfo{person}{Tianqi Chen} {and} \bibinfo{person}{Carlos
  Guestrin}.} \bibinfo{year}{2016}\natexlab{}.
\newblock \showarticletitle{{XGBoost}: A Scalable Tree Boosting System}. In
  \bibinfo{booktitle}{\emph{Proceedings of the 22nd ACM SIGKDD International
  Conference on Knowledge Discovery and Data Mining (KDD)}}.
  \bibinfo{pages}{785--794}.
\newblock
\href{https://doi.org/10.1145/2939672.2939785}{doi:\nolinkurl{10.1145/2939672.2939785}}


\bibitem[Chicco and Jurman(2020)]%
        {chicco2020mcc}
\bibfield{author}{\bibinfo{person}{Davide Chicco} {and}
  \bibinfo{person}{Giuseppe Jurman}.} \bibinfo{year}{2020}\natexlab{}.
\newblock \showarticletitle{The Advantages of the Matthews Correlation
  Coefficient ({MCC}) over {F1} Score and Accuracy in Binary Classification
  Evaluation}.
\newblock \bibinfo{journal}{\emph{BMC Genomics}} \bibinfo{volume}{21},
  \bibinfo{number}{1} (\bibinfo{year}{2020}), \bibinfo{pages}{6}.
\newblock
\href{https://doi.org/10.1186/s12864-019-6413-7}{doi:\nolinkurl{10.1186/s12864-019-6413-7}}


\bibitem[Chung et~al\mbox{.}(2017)]%
        {chung2017longitudinal}
\bibfield{author}{\bibinfo{person}{Taejoong Chung}, \bibinfo{person}{Roland van
  Rijswijk-Deij}, \bibinfo{person}{Balakrishnan Chandrasekaran},
  \bibinfo{person}{David Choffnes}, \bibinfo{person}{Dave Levin},
  \bibinfo{person}{Bruce~M. Maggs}, \bibinfo{person}{Alan Mislove}, {and}
  \bibinfo{person}{Christo Wilson}.} \bibinfo{year}{2017}\natexlab{}.
\newblock \showarticletitle{A Longitudinal, End-to-End View of the {DNSSEC}
  Ecosystem}. In \bibinfo{booktitle}{\emph{26th USENIX Security Symposium
  (USENIX Security 17)}}. \bibinfo{publisher}{USENIX Association},
  \bibinfo{pages}{1307--1322}.
\newblock


\bibitem[Contavalli et~al\mbox{.}(2016)]%
        {rfc7871}
\bibfield{author}{\bibinfo{person}{Carlo Contavalli}, \bibinfo{person}{Wilmer
  van~der Gaast}, \bibinfo{person}{David~C. Lawrence}, {and}
  \bibinfo{person}{Warren Kumari}.} \bibinfo{year}{2016}\natexlab{}.
\newblock \bibinfo{title}{Client Subnet in {DNS} Queries}.
\newblock \bibinfo{howpublished}{RFC 7871, IETF}.
\newblock
\href{https://doi.org/10.17487/RFC7871}{doi:\nolinkurl{10.17487/RFC7871}}


\bibitem[Crocker et~al\mbox{.}(2011)]%
        {rfc6376}
\bibfield{author}{\bibinfo{person}{Dave Crocker}, \bibinfo{person}{Tony
  Hansen}, {and} \bibinfo{person}{Murray~S. Kucherawy}.}
  \bibinfo{year}{2011}\natexlab{}.
\newblock \bibinfo{title}{{DomainKeys} Identified Mail ({DKIM}) Signatures}.
\newblock \bibinfo{howpublished}{RFC 6376 (STD 76), IETF}.
\newblock
\href{https://doi.org/10.17487/RFC6376}{doi:\nolinkurl{10.17487/RFC6376}}


\bibitem[Crocker and Rose(2013)]%
        {rfc6975}
\bibfield{author}{\bibinfo{person}{Steve Crocker} {and} \bibinfo{person}{Scott
  Rose}.} \bibinfo{year}{2013}\natexlab{}.
\newblock \bibinfo{title}{Signaling Cryptographic Algorithm Understanding in
  {DNS} Security Extensions ({DNSSEC})}.
\newblock \bibinfo{howpublished}{RFC 6975, IETF}.
\newblock
\href{https://doi.org/10.17487/RFC6975}{doi:\nolinkurl{10.17487/RFC6975}}


\bibitem[Damas et~al\mbox{.}(2013)]%
        {rfc6891}
\bibfield{author}{\bibinfo{person}{Joao Damas}, \bibinfo{person}{Michael
  Graff}, {and} \bibinfo{person}{Paul Vixie}.} \bibinfo{year}{2013}\natexlab{}.
\newblock \bibinfo{title}{Extension Mechanisms for {DNS} ({EDNS(0)})}.
\newblock \bibinfo{howpublished}{RFC 6891 (STD 75), IETF}.
\newblock
\href{https://doi.org/10.17487/RFC6891}{doi:\nolinkurl{10.17487/RFC6891}}


\bibitem[Eastlake and Andrews(2016)]%
        {rfc7873}
\bibfield{author}{\bibinfo{person}{Donald~E. Eastlake} {and}
  \bibinfo{person}{Mark~P. Andrews}.} \bibinfo{year}{2016}\natexlab{}.
\newblock \bibinfo{title}{Domain Name System ({DNS}) Cookies}.
\newblock \bibinfo{howpublished}{RFC 7873, IETF}.
\newblock
\href{https://doi.org/10.17487/RFC7873}{doi:\nolinkurl{10.17487/RFC7873}}


\bibitem[Fielding et~al\mbox{.}(2022)]%
        {rfc9110}
\bibfield{author}{\bibinfo{person}{Roy~T. Fielding}, \bibinfo{person}{Mark
  Nottingham}, {and} \bibinfo{person}{Julian Reschke}.}
  \bibinfo{year}{2022}\natexlab{}.
\newblock \bibinfo{title}{{HTTP} Semantics}.
\newblock \bibinfo{howpublished}{RFC 9110 (STD 97), IETF}.
\newblock
\href{https://doi.org/10.17487/RFC9110}{doi:\nolinkurl{10.17487/RFC9110}}


\bibitem[Fujiwara et~al\mbox{.}(2017)]%
        {rfc8198}
\bibfield{author}{\bibinfo{person}{Kazunori Fujiwara}, \bibinfo{person}{Akira
  Kato}, {and} \bibinfo{person}{Warren Kumari}.}
  \bibinfo{year}{2017}\natexlab{}.
\newblock \bibinfo{title}{Aggressive Use of {DNSSEC}-Validated Cache}.
\newblock \bibinfo{howpublished}{RFC 8198, IETF}.
\newblock
\href{https://doi.org/10.17487/RFC8198}{doi:\nolinkurl{10.17487/RFC8198}}


\bibitem[Gagliano et~al\mbox{.}(2013)]%
        {rfc6916}
\bibfield{author}{\bibinfo{person}{Roque Gagliano}, \bibinfo{person}{Stephen
  Kent}, {and} \bibinfo{person}{Sean Turner}.} \bibinfo{year}{2013}\natexlab{}.
\newblock \bibinfo{title}{Algorithm Agility Procedure for the Resource Public
  Key Infrastructure ({RPKI})}.
\newblock \bibinfo{howpublished}{RFC 6916 (BCP 182), IETF}.
\newblock
\href{https://doi.org/10.17487/RFC6916}{doi:\nolinkurl{10.17487/RFC6916}}


\bibitem[Goertzen and Stebila(2023)]%
        {goertzen2023arrf}
\bibfield{author}{\bibinfo{person}{Jason Goertzen} {and}
  \bibinfo{person}{Douglas Stebila}.} \bibinfo{year}{2023}\natexlab{}.
\newblock \showarticletitle{Post-Quantum Signatures in {DNSSEC} via
  Request-Based Fragmentation}. In \bibinfo{booktitle}{\emph{Post-Quantum
  Cryptography (PQCrypto)}} \emph{(\bibinfo{series}{LNCS},
  Vol.~\bibinfo{volume}{14154})}. \bibinfo{pages}{535--564}.
\newblock
\href{https://doi.org/10.1007/978-3-031-40003-2_20}{doi:\nolinkurl{10.1007/978-3-031-40003-2_20}}
\newblock
\shownote{arXiv:2211.14196}.


\bibitem[Goldblum et~al\mbox{.}(2023)]%
        {goldblum2023datasetsecurity}
\bibfield{author}{\bibinfo{person}{Micah Goldblum}, \bibinfo{person}{Dimitris
  Tsipras}, \bibinfo{person}{Chulin Xie}, \bibinfo{person}{Xinyun Chen},
  \bibinfo{person}{Avi Schwarzschild}, \bibinfo{person}{Dawn Song},
  \bibinfo{person}{Aleksander M{\k{a}}dry}, \bibinfo{person}{Bo Li}, {and}
  \bibinfo{person}{Tom Goldstein}.} \bibinfo{year}{2023}\natexlab{}.
\newblock \showarticletitle{Dataset Security for Machine Learning: Data
  Poisoning, Backdoor Attacks, and Defenses}.
\newblock \bibinfo{journal}{\emph{IEEE Transactions on Pattern Analysis and
  Machine Intelligence}} \bibinfo{volume}{45}, \bibinfo{number}{2}
  (\bibinfo{year}{2023}), \bibinfo{pages}{1563--1580}.
\newblock
\href{https://doi.org/10.1109/TPAMI.2022.3162397}{doi:\nolinkurl{10.1109/TPAMI.2022.3162397}}


\bibitem[Gong et~al\mbox{.}(2020)]%
        {gong2020modelextraction}
\bibfield{author}{\bibinfo{person}{Xueluan Gong}, \bibinfo{person}{Qian Wang},
  \bibinfo{person}{Yanjiao Chen}, \bibinfo{person}{Wang Yang}, {and}
  \bibinfo{person}{Xinchang Jiang}.} \bibinfo{year}{2020}\natexlab{}.
\newblock \showarticletitle{Model Extraction Attacks and Defenses on
  Cloud-Based Machine Learning Models}.
\newblock \bibinfo{journal}{\emph{IEEE Communications Magazine}}
  \bibinfo{volume}{58}, \bibinfo{number}{12} (\bibinfo{year}{2020}),
  \bibinfo{pages}{83--89}.
\newblock
\href{https://doi.org/10.1109/MCOM.001.2000196}{doi:\nolinkurl{10.1109/MCOM.001.2000196}}


\bibitem[Grinsztajn et~al\mbox{.}(2022)]%
        {grinsztajn2022treebased}
\bibfield{author}{\bibinfo{person}{L{\'e}o Grinsztajn},
  \bibinfo{person}{Edouard Oyallon}, {and} \bibinfo{person}{Ga{\"e}l
  Varoquaux}.} \bibinfo{year}{2022}\natexlab{}.
\newblock \showarticletitle{Why Do Tree-Based Models Still Outperform Deep
  Learning on Tabular Data?}. In \bibinfo{booktitle}{\emph{Advances in Neural
  Information Processing Systems (NeurIPS)}}.
\newblock


\bibitem[Hao et~al\mbox{.}(2013)]%
        {hao2013passivednsfp}
\bibfield{author}{\bibinfo{person}{Shuang Hao}, \bibinfo{person}{Nick
  Feamster}, {and} \bibinfo{person}{Ramakant Pandrangi}.}
  \bibinfo{year}{2013}\natexlab{}.
\newblock \showarticletitle{Towards Passive {DNS} Software Fingerprinting}. In
  \bibinfo{booktitle}{\emph{Proceedings of the 9th Asian Internet Engineering
  Conference (AINTEC)}}. \bibinfo{publisher}{ACM}.
\newblock
\href{https://doi.org/10.1145/2534142.2534144}{doi:\nolinkurl{10.1145/2534142.2534144}}


\bibitem[Hardaker and Kumari(2025a)]%
        {rfc9905}
\bibfield{author}{\bibinfo{person}{Wes Hardaker} {and} \bibinfo{person}{Warren
  Kumari}.} \bibinfo{year}{2025}\natexlab{a}.
\newblock \bibinfo{title}{Deprecating the Use of {SHA-1} in {DNSSEC} Signature
  Algorithms}.
\newblock \bibinfo{howpublished}{RFC 9905, IETF}.
\newblock
\href{https://doi.org/10.17487/RFC9905}{doi:\nolinkurl{10.17487/RFC9905}}


\bibitem[Hardaker and Kumari(2025b)]%
        {rfc9904}
\bibfield{author}{\bibinfo{person}{Wes Hardaker} {and} \bibinfo{person}{Warren
  Kumari}.} \bibinfo{year}{2025}\natexlab{b}.
\newblock \bibinfo{title}{{DNSSEC} Cryptographic Algorithm Recommendation
  Update Process}.
\newblock \bibinfo{howpublished}{RFC 9904, IETF}.
\newblock
\href{https://doi.org/10.17487/RFC9904}{doi:\nolinkurl{10.17487/RFC9904}}


\bibitem[Heftrig et~al\mbox{.}(2021)]%
        {heftrig2021predictive}
\bibfield{author}{\bibinfo{person}{Elias Heftrig}, \bibinfo{person}{Jean-Pierre
  Seifert}, \bibinfo{person}{Haya Shulman}, \bibinfo{person}{Michael Waidner},
  {and} \bibinfo{person}{Nils Wisiol}.} \bibinfo{year}{2021}\natexlab{}.
\newblock \showarticletitle{Poster: Predictive Cipher-Suite Negotiation for
  Boosting Deployment of New Ciphers}. In \bibinfo{booktitle}{\emph{Proceedings
  of the 2021 ACM SIGSAC Conference on Computer and Communications Security
  (CCS '21)}}. \bibinfo{publisher}{ACM}, \bibinfo{pages}{2423--2425}.
\newblock
\href{https://doi.org/10.1145/3460120.3485349}{doi:\nolinkurl{10.1145/3460120.3485349}}


\bibitem[Heftrig et~al\mbox{.}(2024)]%
        {heftrig2024keytrap}
\bibfield{author}{\bibinfo{person}{Elias Heftrig}, \bibinfo{person}{Haya
  Shulman}, \bibinfo{person}{Niklas Vogel}, {and} \bibinfo{person}{Michael
  Waidner}.} \bibinfo{year}{2024}\natexlab{}.
\newblock \showarticletitle{The Harder You Try, The Harder You Fail: The
  {KeyTrap} Denial-of-Service Algorithmic Complexity Attacks on {DNSSEC}}. In
  \bibinfo{booktitle}{\emph{Proceedings of the 2024 ACM SIGSAC Conference on
  Computer and Communications Security (CCS)}}.
\newblock
\href{https://doi.org/10.1145/3658644.3690196}{doi:\nolinkurl{10.1145/3658644.3690196}}
\newblock
\shownote{arXiv:2406.03133}.


\bibitem[Heftrig et~al\mbox{.}(2022)]%
        {heftrig2022servfail}
\bibfield{author}{\bibinfo{person}{Elias Heftrig}, \bibinfo{person}{Haya
  Shulman}, {and} \bibinfo{person}{Michael Waidner}.}
  \bibinfo{year}{2022}\natexlab{}.
\newblock \bibinfo{title}{{SERVFAIL}: The Unintended Consequences of Algorithm
  Agility in {DNSSEC}}.
\newblock \bibinfo{howpublished}{ACM CCS 2022 (poster); arXiv:2205.10608}.
\newblock
\href{https://doi.org/10.1145/3548606.3563517}{doi:\nolinkurl{10.1145/3548606.3563517}}


\bibitem[Heftrig et~al\mbox{.}(2023a)]%
        {heftrig2023downgrading}
\bibfield{author}{\bibinfo{person}{Elias Heftrig}, \bibinfo{person}{Haya
  Shulman}, {and} \bibinfo{person}{Michael Waidner}.}
  \bibinfo{year}{2023}\natexlab{a}.
\newblock \showarticletitle{Downgrading {DNSSEC}: How to Exploit Crypto Agility
  for Hijacking Signed Zones}. In \bibinfo{booktitle}{\emph{32nd USENIX
  Security Symposium (USENIX Security 23)}}. \bibinfo{publisher}{USENIX
  Association}, \bibinfo{pages}{7429--7444}.
\newblock


\bibitem[Heftrig et~al\mbox{.}(2023b)]%
        {heftrig2023offpath}
\bibfield{author}{\bibinfo{person}{Elias Heftrig}, \bibinfo{person}{Haya
  Shulman}, {and} \bibinfo{person}{Michael Waidner}.}
  \bibinfo{year}{2023}\natexlab{b}.
\newblock \showarticletitle{Poster: Off-Path {DNSSEC} Downgrade Attacks}. In
  \bibinfo{booktitle}{\emph{Proceedings of the ACM SIGCOMM 2023 Conference}}.
\newblock
\href{https://doi.org/10.1145/3603269.3610840}{doi:\nolinkurl{10.1145/3603269.3610840}}


\bibitem[Herzberg and Shulman(2013)]%
        {herzberg2013fragmentation}
\bibfield{author}{\bibinfo{person}{Amir Herzberg} {and} \bibinfo{person}{Haya
  Shulman}.} \bibinfo{year}{2013}\natexlab{}.
\newblock \showarticletitle{Fragmentation Considered Poisonous, or:
  One-Domain-to-Rule-Them-All.org}. In \bibinfo{booktitle}{\emph{2013 IEEE
  Conference on Communications and Network Security (CNS)}}.
\newblock
\href{https://doi.org/10.1109/CNS.2013.6682711}{doi:\nolinkurl{10.1109/CNS.2013.6682711}}


\bibitem[Herzberg and Shulman(2015)]%
        {herzberg2015cipher}
\bibfield{author}{\bibinfo{person}{Amir Herzberg} {and} \bibinfo{person}{Haya
  Shulman}.} \bibinfo{year}{2015}\natexlab{}.
\newblock \showarticletitle{Cipher-Suite Negotiation for {DNSSEC}: Hop-by-Hop
  or End-to-End?}
\newblock \bibinfo{journal}{\emph{IEEE Internet Computing}}
  \bibinfo{volume}{19}, \bibinfo{number}{1} (\bibinfo{year}{2015}),
  \bibinfo{pages}{80--84}.
\newblock
\href{https://doi.org/10.1109/MIC.2015.3}{doi:\nolinkurl{10.1109/MIC.2015.3}}


\bibitem[Herzberg et~al\mbox{.}(2014)]%
        {herzberg2014less}
\bibfield{author}{\bibinfo{person}{Amir Herzberg}, \bibinfo{person}{Haya
  Shulman}, {and} \bibinfo{person}{Bruno Crispo}.}
  \bibinfo{year}{2014}\natexlab{}.
\newblock \showarticletitle{Less is More: Cipher-Suite Negotiation for
  {DNSSEC}}. In \bibinfo{booktitle}{\emph{Proceedings of the 30th Annual
  Computer Security Applications Conference (ACSAC)}}.
  \bibinfo{publisher}{ACM}, \bibinfo{pages}{346--355}.
\newblock
\href{https://doi.org/10.1145/2664243.2664283}{doi:\nolinkurl{10.1145/2664243.2664283}}


\bibitem[Hoffman(2023)]%
        {rfc9364}
\bibfield{author}{\bibinfo{person}{Paul~E. Hoffman}.}
  \bibinfo{year}{2023}\natexlab{}.
\newblock \bibinfo{title}{{DNS} Security Extensions ({DNSSEC})}.
\newblock \bibinfo{howpublished}{RFC 9364 (BCP 237), IETF}.
\newblock
\href{https://doi.org/10.17487/RFC9364}{doi:\nolinkurl{10.17487/RFC9364}}


\bibitem[Housley(2015)]%
        {rfc7696}
\bibfield{author}{\bibinfo{person}{Russ Housley}.}
  \bibinfo{year}{2015}\natexlab{}.
\newblock \bibinfo{title}{Guidelines for Cryptographic Algorithm Agility and
  Selecting Mandatory-to-Implement Algorithms}.
\newblock \bibinfo{howpublished}{RFC 7696 (BCP 201), IETF}.
\newblock
\href{https://doi.org/10.17487/RFC7696}{doi:\nolinkurl{10.17487/RFC7696}}


\bibitem[Huston(2023)]%
        {hustonApnicDnssec}
\bibfield{author}{\bibinfo{person}{Geoff Huston}.}
  \bibinfo{year}{2023}\natexlab{}.
\newblock \bibinfo{title}{Measuring the Use of {DNSSEC}}.
\newblock \bibinfo{howpublished}{APNIC Labs,
  \url{https://stats.labs.apnic.net/dnssec}}.
\newblock
\newblock
\shownote{Ad-based user-population measurement; $\sim$30\% validating and
  rising; accessed 2026}.


\bibitem[{IANA}(2024)]%
        {ianaDnssecAlg}
\bibfield{author}{\bibinfo{person}{{IANA}}.} \bibinfo{year}{2024}\natexlab{}.
\newblock \bibinfo{title}{{DNSSEC} Algorithm Numbers}.
\newblock
  \bibinfo{howpublished}{\url{https://www.iana.org/assignments/dns-sec-alg-numbers/}}.
\newblock
\newblock
\shownote{Accessed 2026}.


\bibitem[Lee et~al\mbox{.}(2025)]%
        {lee2025pqdns}
\bibfield{author}{\bibinfo{person}{Juyoul Lee}, \bibinfo{person}{Sanzida
  Hoque}, \bibinfo{person}{Abdullah Aydeger}, {and} \bibinfo{person}{Engin
  Zeydan}.} \bibinfo{year}{2025}\natexlab{}.
\newblock \bibinfo{title}{Quantum-Resistant Domain Name System: A Comprehensive
  System-Level Study}.
\newblock \bibinfo{howpublished}{arXiv preprint arXiv:2506.19943}.
\newblock


\bibitem[Levine(2018)]%
        {rfc8463}
\bibfield{author}{\bibinfo{person}{John Levine}.}
  \bibinfo{year}{2018}\natexlab{}.
\newblock \bibinfo{title}{A New Cryptographic Signature Method for {DomainKeys}
  Identified Mail ({DKIM})}.
\newblock \bibinfo{howpublished}{RFC 8463, IETF}.
\newblock
\href{https://doi.org/10.17487/RFC8463}{doi:\nolinkurl{10.17487/RFC8463}}


\bibitem[Mallick et~al\mbox{.}(2026)]%
        {mallick2026pqstatus}
\bibfield{author}{\bibinfo{person}{Tushin Mallick}, \bibinfo{person}{Ashish
  Kundu}, {and} \bibinfo{person}{Ramana Kompella}.}
  \bibinfo{year}{2026}\natexlab{}.
\newblock \bibinfo{title}{Study of Post Quantum Status of Widely Used
  Protocols}.
\newblock \bibinfo{howpublished}{arXiv preprint arXiv:2603.28728}.
\newblock


\bibitem[Man et~al\mbox{.}(2020)]%
        {man2020saddns}
\bibfield{author}{\bibinfo{person}{Keyu Man}, \bibinfo{person}{Zhiyun Qian},
  \bibinfo{person}{Zhongjie Wang}, \bibinfo{person}{Xiaofeng Zheng},
  \bibinfo{person}{Youjun Huang}, {and} \bibinfo{person}{Haixin Duan}.}
  \bibinfo{year}{2020}\natexlab{}.
\newblock \showarticletitle{{DNS} Cache Poisoning Attack Reloaded: Revolutions
  with Side Channels}. In \bibinfo{booktitle}{\emph{Proceedings of the 2020 ACM
  SIGSAC Conference on Computer and Communications Security (CCS)}}.
  \bibinfo{pages}{1337--1350}.
\newblock
\href{https://doi.org/10.1145/3372297.3417280}{doi:\nolinkurl{10.1145/3372297.3417280}}


\bibitem[M{\"u}ller et~al\mbox{.}(2019)]%
        {muller2019roll}
\bibfield{author}{\bibinfo{person}{Moritz M{\"u}ller}, \bibinfo{person}{Matthew
  Thomas}, \bibinfo{person}{Duane Wessels}, \bibinfo{person}{Wes Hardaker},
  \bibinfo{person}{Taejoong Chung}, \bibinfo{person}{Willem Toorop}, {and}
  \bibinfo{person}{Roland van Rijswijk-Deij}.} \bibinfo{year}{2019}\natexlab{}.
\newblock \showarticletitle{Roll, Roll, Roll Your Root: A Comprehensive
  Analysis of the First Ever {DNSSEC} Root {KSK} Rollover}. In
  \bibinfo{booktitle}{\emph{Proceedings of the Internet Measurement Conference
  (IMC)}}. \bibinfo{publisher}{ACM}, \bibinfo{pages}{1--14}.
\newblock
\href{https://doi.org/10.1145/3355369.3355570}{doi:\nolinkurl{10.1145/3355369.3355570}}


\bibitem[Nosyk et~al\mbox{.}(2024)]%
        {nosyk2024guardians}
\bibfield{author}{\bibinfo{person}{Yevheniya Nosyk}, \bibinfo{person}{Maciej
  Korczy{\'n}ski}, {and} \bibinfo{person}{Andrzej Duda}.}
  \bibinfo{year}{2024}\natexlab{}.
\newblock \bibinfo{title}{Guardians of {DNS} Integrity: A Remote Method for
  Identifying {DNSSEC} Validators Across the Internet}.
\newblock \bibinfo{howpublished}{arXiv preprint arXiv:2405.19851}.
\newblock


\bibitem[Randall et~al\mbox{.}(2020)]%
        {randall2020trufflehunter}
\bibfield{author}{\bibinfo{person}{Audrey Randall}, \bibinfo{person}{Enze Liu},
  \bibinfo{person}{Gautam Akiwate}, \bibinfo{person}{Ramakrishna Padmanabhan},
  \bibinfo{person}{Geoffrey~M. Voelker}, \bibinfo{person}{Stefan Savage}, {and}
  \bibinfo{person}{Aaron Schulman}.} \bibinfo{year}{2020}\natexlab{}.
\newblock \showarticletitle{Trufflehunter: Cache Snooping Rare Domains at Large
  Public {DNS} Resolvers}. In \bibinfo{booktitle}{\emph{Proceedings of the ACM
  Internet Measurement Conference (IMC)}}. \bibinfo{publisher}{ACM},
  \bibinfo{pages}{50--64}.
\newblock
\href{https://doi.org/10.1145/3419394.3423640}{doi:\nolinkurl{10.1145/3419394.3423640}}


\bibitem[Rawat and Jhanwar(2023)]%
        {rawat2024qbf}
\bibfield{author}{\bibinfo{person}{Aditya~Singh Rawat} {and}
  \bibinfo{person}{Mahabir~Prasad Jhanwar}.} \bibinfo{year}{2023}\natexlab{}.
\newblock \showarticletitle{Post-Quantum {DNSSEC} over {UDP} via {QNAME}-Based
  Fragmentation}. In \bibinfo{booktitle}{\emph{Security, Privacy, and Applied
  Cryptography Engineering (SPACE)}} \emph{(\bibinfo{series}{LNCS},
  Vol.~\bibinfo{volume}{14412})}. \bibinfo{pages}{66--85}.
\newblock
\href{https://doi.org/10.1007/978-3-031-51583-5_4}{doi:\nolinkurl{10.1007/978-3-031-51583-5_4}}


\bibitem[Rescorla(2018)]%
        {rfc8446}
\bibfield{author}{\bibinfo{person}{Eric Rescorla}.}
  \bibinfo{year}{2018}\natexlab{}.
\newblock \bibinfo{title}{The Transport Layer Security ({TLS}) Protocol Version
  1.3}.
\newblock \bibinfo{howpublished}{RFC 8446, IETF}.
\newblock
\href{https://doi.org/10.17487/RFC8446}{doi:\nolinkurl{10.17487/RFC8446}}


\bibitem[Rose(2025)]%
        {nist80081r3}
\bibfield{author}{\bibinfo{person}{Scott Rose}.}
  \bibinfo{year}{2025}\natexlab{}.
\newblock \bibinfo{booktitle}{\emph{Secure Domain Name System ({DNS})
  Deployment Guide}}.
\newblock \bibinfo{type}{{T}echnical {R}eport} NIST SP 800-81r3 (initial public
  draft). \bibinfo{institution}{National Institute of Standards and
  Technology}.
\newblock
\href{https://doi.org/10.6028/NIST.SP.800-81r3.ipd}{doi:\nolinkurl{10.6028/NIST.SP.800-81r3.ipd}}


\bibitem[Sadeghzadeh et~al\mbox{.}(2020)]%
        {sadeghzadeh2021advtraffic}
\bibfield{author}{\bibinfo{person}{Amir~Mahdi Sadeghzadeh},
  \bibinfo{person}{Saeed Shiravi}, {and} \bibinfo{person}{Rasool Jalili}.}
  \bibinfo{year}{2020}\natexlab{}.
\newblock \bibinfo{title}{Adversarial Network Traffic: Towards Evaluating the
  Robustness of Deep Learning-Based Network Traffic Classification}.
\newblock \bibinfo{howpublished}{arXiv preprint arXiv:2003.01261}.
\newblock


\bibitem[Samuel et~al\mbox{.}(2010)]%
        {samuel2010survivable}
\bibfield{author}{\bibinfo{person}{Justin Samuel}, \bibinfo{person}{Nick
  Mathewson}, \bibinfo{person}{Justin Cappos}, {and} \bibinfo{person}{Roger
  Dingledine}.} \bibinfo{year}{2010}\natexlab{}.
\newblock \showarticletitle{Survivable Key Compromise in Software Update
  Systems}. In \bibinfo{booktitle}{\emph{Proceedings of the 17th ACM Conference
  on Computer and Communications Security (CCS)}}.
\newblock
\href{https://doi.org/10.1145/1866307.1866315}{doi:\nolinkurl{10.1145/1866307.1866315}}


\bibitem[Santesson et~al\mbox{.}(2013)]%
        {rfc6960}
\bibfield{author}{\bibinfo{person}{Stefan Santesson}, \bibinfo{person}{Michael
  Myers}, \bibinfo{person}{Rich Ankney}, \bibinfo{person}{Ambarish Malpani},
  \bibinfo{person}{Slava Galperin}, {and} \bibinfo{person}{Carlisle Adams}.}
  \bibinfo{year}{2013}\natexlab{}.
\newblock \bibinfo{title}{{X.509} {Internet} Public Key Infrastructure Online
  Certificate Status Protocol -- {OCSP}}.
\newblock \bibinfo{howpublished}{RFC 6960, IETF}.
\newblock
\href{https://doi.org/10.17487/RFC6960}{doi:\nolinkurl{10.17487/RFC6960}}


\bibitem[Schaad et~al\mbox{.}(2019)]%
        {rfc8551}
\bibfield{author}{\bibinfo{person}{Jim Schaad}, \bibinfo{person}{Blake
  Ramsdell}, {and} \bibinfo{person}{Sean Turner}.}
  \bibinfo{year}{2019}\natexlab{}.
\newblock \bibinfo{title}{Secure/Multipurpose {Internet} Mail Extensions
  ({S/MIME}) Version 4.0 Message Specification}.
\newblock \bibinfo{howpublished}{RFC 8551, IETF}.
\newblock
\href{https://doi.org/10.17487/RFC8551}{doi:\nolinkurl{10.17487/RFC8551}}


\bibitem[Schomp et~al\mbox{.}(2013)]%
        {schomp2013clientside}
\bibfield{author}{\bibinfo{person}{Kyle Schomp}, \bibinfo{person}{Tom
  Callahan}, \bibinfo{person}{Michael Rabinovich}, {and} \bibinfo{person}{Mark
  Allman}.} \bibinfo{year}{2013}\natexlab{}.
\newblock \showarticletitle{On Measuring the Client-Side {DNS} Infrastructure}.
  In \bibinfo{booktitle}{\emph{Proceedings of the 2013 Internet Measurement
  Conference (IMC)}}. \bibinfo{publisher}{ACM}, \bibinfo{pages}{77--90}.
\newblock
\href{https://doi.org/10.1145/2504730.2504734}{doi:\nolinkurl{10.1145/2504730.2504734}}


\bibitem[Shah et~al\mbox{.}(2024)]%
        {shah2024doublesigned}
\bibfield{author}{\bibinfo{person}{Syed~W. Shah}, \bibinfo{person}{Lei Pan},
  \bibinfo{person}{Din Duc~Nha Nguyen}, \bibinfo{person}{Robin Doss},
  \bibinfo{person}{Warren Armstrong}, {and} \bibinfo{person}{Praveen
  Gauravaram}.} \bibinfo{year}{2024}\natexlab{}.
\newblock \bibinfo{title}{Double-Signed Fragmented {DNSSEC} for Countering
  Quantum Threat}.
\newblock \bibinfo{howpublished}{arXiv preprint arXiv:2411.07535}.
\newblock


\bibitem[Shokri et~al\mbox{.}(2017)]%
        {shokri2017membership}
\bibfield{author}{\bibinfo{person}{Reza Shokri}, \bibinfo{person}{Marco
  Stronati}, \bibinfo{person}{Congzheng Song}, {and} \bibinfo{person}{Vitaly
  Shmatikov}.} \bibinfo{year}{2017}\natexlab{}.
\newblock \showarticletitle{Membership Inference Attacks Against Machine
  Learning Models}. In \bibinfo{booktitle}{\emph{2017 IEEE Symposium on
  Security and Privacy (SP)}}. \bibinfo{pages}{3--18}.
\newblock
\href{https://doi.org/10.1109/SP.2017.41}{doi:\nolinkurl{10.1109/SP.2017.41}}


\bibitem[Shrishak and Shulman(2021)]%
        {shrishak2021negotiate}
\bibfield{author}{\bibinfo{person}{Kris Shrishak} {and} \bibinfo{person}{Haya
  Shulman}.} \bibinfo{year}{2021}\natexlab{}.
\newblock \showarticletitle{Negotiating {PQC} for {DNSSEC}}. In
  \bibinfo{booktitle}{\emph{51st Annual IEEE/IFIP International Conference on
  Dependable Systems and Networks Workshops (DSN-S)}}.
\newblock
\href{https://doi.org/10.1109/DSN-S52858.2021.00015}{doi:\nolinkurl{10.1109/DSN-S52858.2021.00015}}


\bibitem[Suela et~al\mbox{.}(2025)]%
        {gentosuela2025coredns}
\bibfield{author}{\bibinfo{person}{Julio~Gento Suela}, \bibinfo{person}{Javier
  Blanco-Romero}, \bibinfo{person}{Florina~Almenares Mendoza}, {and}
  \bibinfo{person}{Daniel D{\'\i}az-S{\'a}nchez}.}
  \bibinfo{year}{2025}\natexlab{}.
\newblock \showarticletitle{Implementing and Evaluating Post-Quantum {DNSSEC}
  in {CoreDNS}}. In \bibinfo{booktitle}{\emph{28th ACM International Conference
  on Modeling, Analysis and Simulation of Wireless and Mobile Systems
  (MSWiM)}}.
\newblock
\href{https://doi.org/10.1109/MSWiM67937.2025.11308970}{doi:\nolinkurl{10.1109/MSWiM67937.2025.11308970}}
\newblock
\shownote{arXiv:2507.09301}.


\bibitem[van Rijswijk-Deij et~al\mbox{.}(2017)]%
        {vanrijswijk2017rootcanary}
\bibfield{author}{\bibinfo{person}{Roland van Rijswijk-Deij},
  \bibinfo{person}{Taejoong Chung}, \bibinfo{person}{David Choffnes},
  \bibinfo{person}{Alan Mislove}, {and} \bibinfo{person}{Willem Toorop}.}
  \bibinfo{year}{2017}\natexlab{}.
\newblock \showarticletitle{The Root Canary: Monitoring and Measuring the
  {DNSSEC} Root Key Rollover}. In \bibinfo{booktitle}{\emph{Proceedings of the
  SIGCOMM Posters and Demos}}.
\newblock
\href{https://doi.org/10.1145/3123878.3131987}{doi:\nolinkurl{10.1145/3123878.3131987}}


\bibitem[van Rijswijk-Deij et~al\mbox{.}(2014)]%
        {vanrijswijk2014ddos}
\bibfield{author}{\bibinfo{person}{Roland van Rijswijk-Deij},
  \bibinfo{person}{Anna Sperotto}, {and} \bibinfo{person}{Aiko Pras}.}
  \bibinfo{year}{2014}\natexlab{}.
\newblock \showarticletitle{{DNSSEC} and Its Potential for {DDoS} Attacks: A
  Comprehensive Measurement Study}. In \bibinfo{booktitle}{\emph{Proceedings of
  the 2014 Internet Measurement Conference (IMC)}}. \bibinfo{publisher}{ACM},
  \bibinfo{pages}{449--460}.
\newblock
\href{https://doi.org/10.1145/2663716.2663731}{doi:\nolinkurl{10.1145/2663716.2663731}}


\bibitem[Weiler and Blacka(2013)]%
        {rfc6840}
\bibfield{author}{\bibinfo{person}{Samuel Weiler} {and} \bibinfo{person}{David
  Blacka}.} \bibinfo{year}{2013}\natexlab{}.
\newblock \bibinfo{title}{Clarifications and Implementation Notes for {DNS}
  Security ({DNSSEC})}.
\newblock \bibinfo{howpublished}{RFC 6840, IETF}.
\newblock
\href{https://doi.org/10.17487/RFC6840}{doi:\nolinkurl{10.17487/RFC6840}}


\bibitem[Wouters and Sury(2019)]%
        {rfc8624}
\bibfield{author}{\bibinfo{person}{Paul Wouters} {and}
  \bibinfo{person}{Ond{\v{r}}ej Sury}.} \bibinfo{year}{2019}\natexlab{}.
\newblock \bibinfo{title}{Algorithm Implementation Requirements and Usage
  Guidance for {DNSSEC}}.
\newblock \bibinfo{howpublished}{RFC 8624, IETF}.
\newblock
\href{https://doi.org/10.17487/RFC8624}{doi:\nolinkurl{10.17487/RFC8624}}


\bibitem[Xu et~al\mbox{.}(2023)]%
        {xu2023centrality}
\bibfield{author}{\bibinfo{person}{Chengxi Xu}, \bibinfo{person}{Yunyi Zhang},
  \bibinfo{person}{Fan Shi}, \bibinfo{person}{Hong Shan},
  \bibinfo{person}{Bingyang Guo}, \bibinfo{person}{Yuwei Li}, {and}
  \bibinfo{person}{Pengfei Xue}.} \bibinfo{year}{2023}\natexlab{}.
\newblock \showarticletitle{Measuring the Centrality of {DNS} Infrastructure in
  the Wild}.
\newblock \bibinfo{journal}{\emph{Applied Sciences}} \bibinfo{volume}{13},
  \bibinfo{number}{9} (\bibinfo{year}{2023}), \bibinfo{pages}{5739}.
\newblock
\href{https://doi.org/10.3390/app13095739}{doi:\nolinkurl{10.3390/app13095739}}


\bibitem[Zalewski({[n.\,d.]})]%
        {zalewski2014p0f}
\bibfield{author}{\bibinfo{person}{Micha{\l} Zalewski}.}
  \bibinfo{year}{[n.\,d.]}\natexlab{}.
\newblock \bibinfo{title}{p0f v3: Passive Traffic Fingerprinting}.
\newblock \bibinfo{howpublished}{\url{https://lcamtuf.coredump.cx/p0f3/}}.
\newblock
\newblock
\shownote{Accessed 2026}.


\bibitem[Zhang et~al\mbox{.}(2025)]%
        {zhang2025dnssecverif}
\bibfield{author}{\bibinfo{person}{Qifan Zhang}, \bibinfo{person}{Zilin Shen},
  \bibinfo{person}{Imtiaz Karim}, \bibinfo{person}{Elisa Bertino}, {and}
  \bibinfo{person}{Zhou Li}.} \bibinfo{year}{2025}\natexlab{}.
\newblock \bibinfo{title}{Proving {DNSSEC} Correctness: A Formal Approach to
  Secure Domain Name Resolution}.
\newblock \bibinfo{howpublished}{arXiv preprint arXiv:2512.11431}.
\newblock


\end{thebibliography}

\end{document}